\documentclass[%
 reprint,
 superscriptaddress,
 nofootinbib,
 nobibnotes,
 amsmath,amssymb,
 aps,
 prx,
 floatfix,
]{revtex4-2}

\usepackage{graphicx}
\usepackage{dcolumn}
\usepackage{bm}
\usepackage{lipsum}
\usepackage{comment}
\usepackage[colorlinks,linkcolor=blue,urlcolor=blue, citecolor=blue]{hyperref}
\usepackage{xcolor}
\usepackage[english]{babel}
\usepackage{orcidlink}

\allowdisplaybreaks

\input{macros.sty}

\begin{document}
\setcounter{secnumdepth}{3}

\preprint{APS/123-QED}

\renewcommand{\thefootnote}{\fnsymbol{footnote}}

\title{An Optical Clock Without White Frequency Noise}

\author{Felix Russo\,\orcidlink{0009-0005-8975-2245}}
 \email{felix.russo@tuwien.ac.at}
\thanks{equal contributions.}
\affiliation{Technische Universit{\"a}t Wien, Institut für theoretische Physik, 1040 Vienna, Austria}

\author{Florian Meier\,\orcidlink{0000-0003-4337-3846}}
 \email{florianmeier256@gmail.com}
\thanks{equal contributions.}
 \affiliation{Technische Universit{\"a}t Wien, Institut für theoretische Physik, 1040 Vienna, Austria}
\affiliation{Technische Universit\"{a}t Wien, Atominstitut, Stadionallee 2, 1020 Vienna, Austria}

\author{Marcus Huber\,\orcidlink{0000-0003-1985-4623}}
 \email{marcus.huber@tuwien.ac.at}
\thanks{equal supervision.}
\affiliation{Technische Universit\"{a}t Wien, Atominstitut, Stadionallee 2, 1020 Vienna, Austria}
\affiliation{Vienna Center for Quantum Science and Technology, TU Wien, 1020 Vienna, Austria}
\affiliation{Institute for Quantum Optics and Quantum Information - IQOQI Vienna, Austrian Academy of Sciences, Boltzmanngasse 3, 1090 Vienna, Austria}
\author{Thomas Pohl\,\orcidlink{0000-0002-4093-3644}}
 \email{thomas.pohl@itp.tuwien.ac.at}
\thanks{equal supervision.}
 \affiliation{Technische Universit{\"a}t Wien, Institut für theoretische Physik, 1040 Vienna, Austria}

\begin{abstract}
Improving the frequency stability of optical clocks is a central challenge in precision timekeeping. Ultimately, the attainable stability is limited by white frequency noise. Current optical clocks are remarkably successful at reducing this noise. Removing it entirely, however, remains a fundamental problem. Here, we investigate an open quantum system in which many-body effects give rise to an emergent collective oscillation. We show that this collective mode can be exploited to fully eliminate the phase diffusion of an input signal, thereby achieving an optical clock without white frequency noise.
\end{abstract}

\maketitle

\begin{figure*}[ht]
    \centering
    \includegraphics[width=\linewidth]{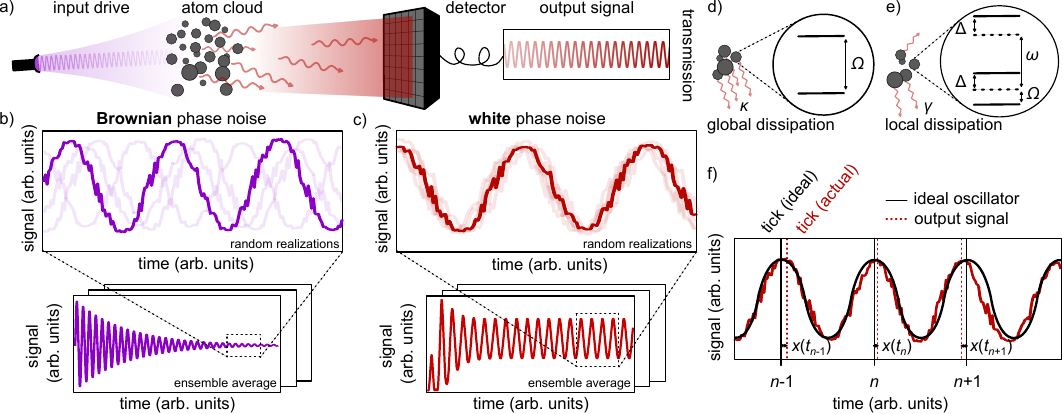}
    \caption{Overview of the setup.
    a) A time crystal is an interacting quantum many-body system driven by a continuous light field (left) and subject to dissipation (right).
    b) A realistic input drive is subject to Brownian phase noise. Upper panel: phase diffusion leads to broadly distributed signal phases at late times. 
    Lower panel: averaging over many realizations of the laser noise, one obtains a damped signal.
    c) The output of the time crystal is an oscillation subject to white phase noise. Upper panel: single realizations of the signal have a random but non-drifting phase. 
    Lower panel: averaging over many realizations of the time-crystal output does not lead to damping due to the absence of phase diffusion.
    d,e) We consider two types of time crystals in this work. d) A PO-based time crystal: spin-1/2 Dicke-type model with a resonant drive of Rabi frequency $\Omega$ and global dissipation of rate $\kappa$. e) An LC-based time crystal: spin-1 Rydberg model driven by two lasers with Rabi frequencies $\Omega$ and $\omega$ and detuning $\Delta$, subject to 
    local dissipation of rate $\gamma$.
    f) The oscillator can be used as a clock by identifying oscillation peaks as `ticks' of the clock, with the corresponding timing error $x$.
    }
    \label{fig:setup}
\end{figure*}

Today’s best clocks are based on lasers at optical frequencies~\cite{Ludlow2015,Riehle2015,
schulte2020prospects,fortier_optical_2026}.
Naively, one could envision timekeeping based on counting the number of laser oscillation cycles as ticks of the clock: elementary time increments could, for example, occur each time the amplitude reaches a local maximum. However, such a clock comes with two pitfalls: optical frequencies cannot be resolved by current-day electronics~\cite{bisht2026precision}, and lasers are inherently noisy.
While the former is merely a technical problem and can be resolved by measuring the beat frequency between the laser and an optical frequency comb~\cite{udem1999absolute,jones2000carrier}, the latter remains a fundamental challenge.

A perfect laser would in principle allow for clock ticks at exact multiples of the laser's inverse frequency.
A realistic, noisy laser, on the other hand, will be prone to timekeeping errors due to a random phase offset relative to an ideal oscillator.
In practice, lasers are ultimately limited by random fluctuations of their frequency, often modeled as \textit{white frequency noise}~\cite{Ludlow2015}.
Such frequency errors add up over time and result in a \textit{Brownian random walk of the laser phase}.
Optical atomic clocks reduce this error by stabilizing the laser frequency via feedback on an ensemble of atoms or ions with a narrow linewidth.
The energy separation of the ensemble sets the frequency standard: since the transition frequency is an intrinsic property of the particles, it can serve as a reference independent of the technological implementation of the laser.

Improving frequency stability is a fundamental goal in precision timekeeping.
Remarkable success has been achieved by reducing laser noise~\cite{kessler2012sub,matei20171,zhang2017ultrastable}, increasing the ensemble size~\cite{campbell_fermi-degenerate_2017,aeppli2024clock}, spin squeezing~\cite{pedrozo2020entanglement,eckner2023realizing,robinson2024direct,dietze2026entanglement}, and by using multiple clocks or by efficiently allocating the atomic resources to go beyond the decoherence limit of the laser~\cite{takamoto2011frequency,schioppo_ultrastable_2017,clements_lifetime-limited_2020,zheng_differential_2022,kim_improved_2023,ma_enhancing_2025}.
Further improvements are expected from novel clocks where nuclear transitions are used for feedback~\cite{Tiedau2024,Zhang2024a,Higgins2025}.
However, while all these advances reduce the rate at which timekeeping errors accumulate, they do not eliminate the phase random walk.

Here, we introduce a paradigm that achieves this feat and enables stable clocks beyond Brownian phase noise. The idea is based on a recently discovered non-equilibrium phase of matter, which can emerge in driven-dissipative quantum systems: continuous time crystals~\cite{iemini2018boundary,kesler_emergent_2019,chan_limit-cycle_2015,kongkhambut_observation_2022,li_time_2024,liu_photonic_2023,greilich_robust_2024,zhu_dicke_2019}.
Usually, open quantum systems approach a stationary state due to the time-translational symmetry of the underlying evolution generator.
In time crystals, however, this symmetry is spontaneously broken: macroscopic observables, such as the transmittance of laser light, oscillate indefinitely and can be recorded as a timekeeping signal (Fig.~\ref{fig:setup}a).
Crucially, the time-crystalline oscillation frequency does not depend solely on the input drive but is an inherent property of the system's dissipation and many-body interactions.

Recent works have investigated the photon statistics of time crystals under the assumption of a perfectly monochromatic drive~\cite{viotti2025quantum,singh2026quantum}. In the following, we show that the time-crystal models considered therein lose their beneficial timekeeping properties once subjected to a realistic laser. We provide an intuitive explanation for the fragility of these systems and, guided by this intuition, identify a second class of time crystals that is robust to phase noise. For the latter, we show that, while a realistic input drive eventually loses phase coherence (Fig.~\ref{fig:setup}b), the phase error of the time-crystal output can be made arbitrarily small (Fig.~\ref{fig:setup}c). Frequency stabilization via our proposed mechanism could for example be achieved in Rydberg quantum simulators~\cite{wadenpfuhl_emergence_2023,wu2024dissipative}, making time crystals promising candidates for mitigating laser decoherence in atomic clocks.

\section{Model}
We study a laser subject to frequency noise 
\begin{align}
\label{eq:Efield}
\begin{split}
    \Efield(t) &= \Efield_0 \cos(\laserFreq t + \phi(t)),
\end{split}    
\end{align}
where $\laserFreq$ is the desired laser frequency and $\phi(t)$ is the random phase accumulated from frequency fluctuations.
Apart from other technical noise sources, lasers are fundamentally limited by white frequency noise stemming from random photon phases in spontaneous emission processes.
Since the phase is the stochastic integral of the white frequency noise, it acquires a drift and performs a random walk described by
\begin{align}
\label{eq:dphi}
    \dd \phi(t) = \sqrt{2D} \dd W,
\end{align}
where $\dd W$ is the Wiener increment and $2D$ is the equal-time variance of the white frequency noise. When averaging over many noise realizations, phase diffusion leads to a damping of the laser oscillation on the ensemble level (Fig.~\ref{fig:setup}b).

In the following, we apply such lasers to energy transitions in an open quantum system governed by a non-Hermitian many-body Hamiltonian $\ham$ and a set of jump operators $\{\jumpOp_k\}$ with associated rates $\{ \gamma_k\}$ (full Hamiltonian given in Appendix~\ref{app:tc-models}). For brevity, we treat the spin-1/2 case here and refer to Appendix~\ref{app:rotating-picture} for spin-1 calculations, where two noisy lasers are applied. Denoting the energy levels as $\ket{\gr}$ and $\ket{\ex}$ and introducing the total population of the upper energy level as $\Pop{\ex} = \sum_k \ket{\ex}_k\bra{\ex}$, we find a stochastic Hamiltonian in the rotating picture ($\hbar = 1$)
\begin{align}
\label{eq:effH}
\begin{split}
    \effHam
    &= \ham - \frac{\dd \phi}{\dd t} \Pop{\ex} - \imagUnit D \Pop{\ex}^2.
\end{split}
\end{align}
Here, the first two terms correspond to the non-Hermitian many-body Hamiltonian including a fluctuating detuning 
$\Delta(t) = \Delta + \frac{\dd \phi}{\dd t}$. The third term describes an additional non-Hermitian contribution that arises due to the noisy drive.

The (normalized) wavefunction conditioned on a set of jumps and a given noise realization can be obtained by solving the stochastic Schrödinger equation,
\begin{align}
\label{eq:stochastic-seq}
\begin{split}
    \dd\condPsi 
    &= -\imagUnit \effHam \condPsi \dd t \\
    &\equalPhantom+ \sum_k \left( \frac{\jumpOp_k }{\expVal{\jumpOpDag_k \opL_k}} - 1 \right) \condPsi \dd N_k,
\end{split}
\end{align}
where $\dd N_k \in \{0, 1\}$ is a random Poisson increment.
Here, the second term describes the projection of the wavefunction when a jump in the $k$th channel has occurred. When averaging over many of these quantum trajectories, one effectively solves a master equation in Lindblad form, where dissipative contributions arise due to quantum jumps and the noise (Appendix~\ref{app:master-eq}). Notably, due to the many-body character of the system, solving Eq.~\eqref{eq:stochastic-seq} in general requires a computational effort that scales exponentially with the particle number $N$.

The central idea of our work is to construct a clock from observables of the many-body system. To this end, we determine the conditional expectation value along a single measurement run $\expVal{\opO}_\text{c} = \condPsiDag \opO \condPsi$ and evaluate it as a clock signal  (Fig.~\ref{fig:setup}f), see Appendix~\ref{SM:tick_identification}. The elapsed time can directly be inferred from the number of oscillation cycles divided by the average oscillation frequency.
Ideally, the quantum system would transform the random-walk phase noise (i.e., white frequency noise) from Eq.~\eqref{eq:dphi} to white phase noise, leading to an eternally bounded timekeeping error. On the ensemble level, the absence of phase drifts enables a perfectly stable oscillation (Fig.~\ref{fig:setup}c). However, in the absence of decoherence-free subspaces \cite{buca_non-stationary_2019}, an open quantum system usually approaches a time-independent stationary state.
In other words, the systems' dynamics are damped on the ensemble level even for monochromatic drives, reflecting the time-translational symmetry of the underlying Lindblad master equation.

This limitation is overcome by continuous time crystals, i.e., systems where an intricate interplay of dissipation, drive, and many-body interactions leads to time-translational symmetry breaking. Instead of approaching a time-independent state, the system observables oscillate at an intrinsically determined frequency. With a few recent exceptions \cite{wang2025boundary,russo2025quantum}, this phenomenon can be understood using a mean-field treatment: in the thermodynamic limit, quantum correlations can be neglected, and the dynamics of macroscopic observables is governed by a small set of nonlinear equations \cite{mattes2025long}. In this framework, the emergence of time-crystalline order is linked to a bifurcation, where an attractive fixed point is either annihilated or becomes unstable, making way for a periodic solution \cite{strogatz_nonlinear_2024}.

\begin{figure}
    \centering
        \includegraphics[width=\linewidth]{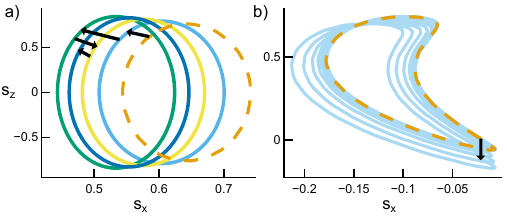} 
\caption{Phase-space picture.
We perform mean-field simulations of the time-crystalline phases in the thermodynamic limit. Unperturbed trajectories are indicated via an orange dashed line. At discrete time intervals, we perturb the spin as indicated by black arrows. a) PO-based time crystal. The observables oscillate along marginally stable trajectories in phase space. When these trajectories are perturbed, the dynamics jumps to an adjacent solution. b) LC-based time crystal. A perturbation is corrected via the attractive nature of the limit cycle, and the system returns to the only stable trajectory. See Appendix~\ref{app:tc-models} for parameters.}
\label{fig:phase-space}
\end{figure}

In particular, there are two main nonlinear bifurcation mechanisms that lead to time-translational symmetry breaking. On the one hand, a stable fixed point can coincide with an unstable fixed point as a parameter is varied. The two fixed points annihilate each other, and two center points emerge, which are neither attractive nor repulsive. After the bifurcation, the systems starts cycling around these centers on non-isolated periodic orbits (POs). Here, non-isolated means that each periodic orbit has another distinct orbit arbitrarily close to it. As a consequence, a perturbation to the system causes it to jump between oscillatory solutions (Fig.~\ref{fig:phase-space}a). Such a mechanism is observed in a Dicke spin-1/2 model subject to global dissipation (Fig.~\ref{fig:setup}d), which is considered the canonical model of continuous time-translational symmetry  breaking in driven-dissipative systems and can be realized in a lossy optical cavity~\cite{ferioli_non-equilibrium_2023}.

On the other hand, a stable fixed point can lose its stability and give rise to a limit cycle (LC), i.e., an attractive, isolated, and periodic trajectory in phase space. This mechanism, generally known to as supercritical Hopf bifurcation, can be observed in spin-1 models with local dissipation (Fig.~\ref{fig:setup}e), which are implemented using Rydberg ensembles \cite{wadenpfuhl_emergence_2023,wu2024dissipative}.
Crucially, an LC differs fundamentally from a PO: when perturbed, the dynamics returns to the same oscillatory solution due to the attractive properties of the LC (Fig.~\ref{fig:phase-space}b). 

\section{Robustness}
To test the robustness of these two classes of time crystals, we subject the models to random-walk phase noise (cf. Eq.~\eqref{eq:dphi}) and compute ensemble-averaged expectation values. The inclusion of noise leads to qualitative deviations from mean-field predictions, and requires a beyond-mean-field treatment (Appendix~\ref{app:master-eq}). To access the dynamics in the thermodynamic limit, we perform a second-order cumulant expansion, which accounts for two-body quantum correlations and agrees well with exact simulations for large particle numbers (Appendix~\ref{app:ce} and \ref{SM:amplitude_damping_Dicke_TC})~\cite{kubo_generalized_1962}. 

\begin{figure}
    \centering
        \includegraphics[width=\linewidth]{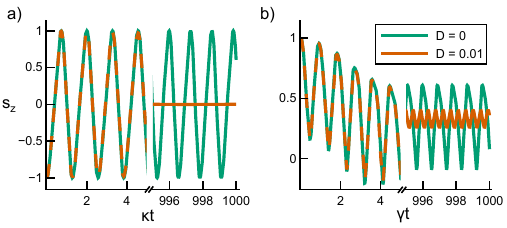} 
\caption{Ensemble-averaged dynamics.
The data is obtained from a second-order cumulant expansion in the thermodynamic limit. We show early and late-time dynamics with and without noise for a) the PO-based and b) the LC-based time crystal. The simulation time scale is determined by the dissipation rates $\kappa$ and $\gamma$. See Appendix~\ref{app:tc-models} for parameters.}
\label{fig:dynamics-2ce}
\end{figure}

Our numerics show that time-crystalline order is lost in the PO-based model upon the inclusion of noise (Fig.~\ref{fig:dynamics-2ce}a). The particle dynamics thus inherits statistics from the input drive: while single trajectories oscillate, their ensemble average is homogeneous in time due to a phase drift in the signal. In other words, the random-walk noise persists in the system output and destroys any long-time phase coherence.

On the other hand, in the LC-based model, time-crystalline order prevails despite the noisy source (Fig.~\ref{fig:dynamics-2ce}b). This demonstrates a remarkable property: due to the intrinsically stabilizing combination of dissipation and many-body interactions, the system creates coherence from a phase-diffusive source. The time crystal thus effectively converts random-walk phase noise to white phase noise, removing the input drift.

Intuitively, this can be understood via the underlying nonlinear phenomena: for PO-based time crystals, there are infinitely many marginally stable oscillatory trajectories. When the system is perturbed, it jumps between solutions, directly transferring the random walk of the laser phase to a random walk between periodic orbits (Fig.~\ref{fig:phase-space}a). For long times, the system thus explores the entire phase space, leading to an eventual damping of the dynamics on the ensemble level (Fig.~\ref{fig:dynamics-2ce}a). LC-based time crystals, on the other hand, feature only a single stable trajectory. Upon perturbation, the dynamics returns to the LC due to its attractive properties, preventing a random walk and the exploration of the entire phase space  (Fig.~\ref{fig:phase-space}b). While the noise leads to a smaller oscillatory amplitude, it does not entail the loss of phase coherence on the ensemble level (Fig.~\ref{fig:dynamics-2ce}b).
\section{Clock Performance}
To analyze the timekeeping properties of these models subjected to a noisy drive, we simulate the exact dynamics of finite systems with individual quantum trajectories (Appendix~\ref{app:mps}). Employing Eq.~\eqref{eq:stochastic-seq}, we compute the conditional expectation value of the total atomic coherence $\sum_k \expVal{\ket{\gr}_k\bra{\ex}}_\text{c}$, which we use for time estimation. Experimentally, this quantity can be accessed by performing a transmission measurement via homodyne detection~\cite{wiseman2009quantum}. 

We first evaluate the timing error $x(t)$, which is calculated from the phase difference between the conditional observable and an ideal oscillator (Fig.~\ref{fig:setup}f). Here, the frequency of the ideal reference is determined via the time crystal's Fourier spectrum (Appendix~\ref{SM:tick_identification}).
Based on the timing error, we then compute the Allan deviation $\adev$ (Appendix~\ref{SM:tick_identification}).
The latter is conventionally used to quantify the stability of an oscillator's frequency over some time interval $\tau$ and can intuitively be understood as the \textit{fractional frequency error}~\cite{Allan1966,Riley2008}. While the Allan deviation decreases like $\adev \propto \tau^{-\frac{1}{2}}$ for random-walk phase noise (i.e., white frequency noise), its scaling improves to $\adev \propto \tau^{-1}$ in the case of white phase noise.

\begin{figure}
    \centering
    \includegraphics[width=\linewidth]{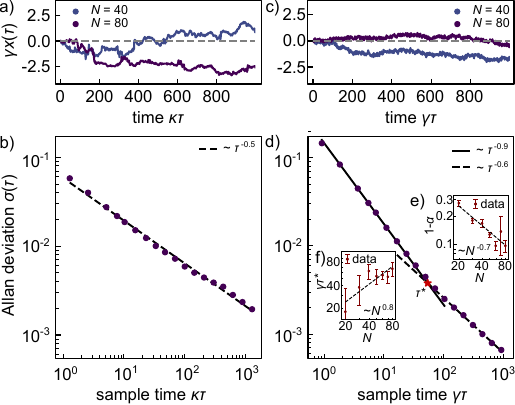}
    \caption{Allan deviation error analysis.
    a) The timekeeping error for the PO-based time crystal performs a random walk regardless of the system size.
    b) A fit (dashed line) to the Allan deviation for $N = 80$ shows the characteristic scaling of random-walk phase noise.
    c) For the LC-based time crystal, white phase noise dominates the timekeeping error. Residual random-walk noise is suppressed by increasing system size.
    d) The Allan deviation for $N=80$ transitions from an approximate white-phase-noise (solid line) to a random-walk scaling (dashed line) around $\tau^*$ due to finite-size effects. 
    Inset e) The power law $\tau^{-\alpha}$ for short times approaches the white-noise limit $\tau^{-1}$ for large~$N$.
    Inset f) The estimated crossover time $\tau^*$ grows with~$N$.
    Error bars in both insets indicate the sample error over different tick-identification thresholds (Appendix~\ref{SM:tick_identification}).
    See Appendix~\ref{app:tc-models} for parameters.
}
\label{fig:adev}
\end{figure}

In Fig.~\ref{fig:adev}, we analyze the clock performance of the time crystal observables. We find that the PO time crystal exhibits a random-walk timing error (Fig.~\ref{fig:adev}a) and a decay of the Allan deviation $\adev \propto \tau^{-\frac{1}{2}}$ (Fig.~\ref{fig:adev}b). We thus observe the same scaling of the Allan deviation as when directly processing the laser output.

For the LC-based time crystal, on the other hand, the random-walk timing error of the input can be arbitrarily suppressed for high particle numbers $N$ (Fig.~\ref{fig:adev}c).
This $N$ dependence arises because the noise-resistant time-crystalline phase emerges in the thermodynamic limit $N \rightarrow \infty$.
For finite particle numbers, there is always a nonzero damping rate, which decreases as a function of $N$.
Indeed, we find an improved scaling of the Allan deviation below a critical integration time $\tau^*(N)$
\begin{align}
\label{eq:adev-scaling}
    \adev \propto \begin{cases}
        \tau^{-\alpha} \text{, $\alpha > \frac{1}{2}$} &\text{ for } \tau \ll \tau^*(N) \\
        \tau^{-\frac{1}{2}} &\text{ for } \tau \gg \tau^*(N)
    \end{cases}.
\end{align}
As the time-crystalline phase is approached, the crossover time diverges $\lim_{N\rightarrow\infty} 1/\tau^* = 0$.
Moreover, the early-time exponent converges to the white-noise limit $\lim_{N\rightarrow\infty} \alpha = 1$, indicating an entirely undamped oscillation in the thermodynamic limit despite the noisy drive (Fig.~\ref{fig:adev}d).
The frequency stability of the LC-based time crystal is thus qualitatively improved compared to the input, which is subject to the phase diffusion that typically impacts optical clocks.
\section{Outlook}
Previous studies of continuous time crystals in driven-dissipative quantum systems assume a monochromatic external source. While the underlying master equation is time-translation invariant in a rotating frame, the corresponding model nevertheless relies on a perfectly time-periodic drive. This raises an important question: is time-crystalline order ultimately a consequence of an idealized external source, or is it a genuine property of the interacting many-body system? Our work suggests a close connection of this question to timekeeping performance and demonstrates that LC-based time crystals, as observed in Rydberg vapors \cite{wadenpfuhl_emergence_2023,wu2024dissipative} and semiconductor electron spins  \cite{greilich_robust_2024}, constitute a robust phase of matter that persists under imperfect driving in the presence of random-walk phase noise. A systematic classification of time crystals in diverse platforms according to their stability with respect to perturbations presents an interesting direction for future work.

Optical clocks operate at high frequencies of the order of $\laserFreq \sim10^{15}$~Hz, which require down-conversion to the microwave domain for timekeeping applications \cite{doi:10.1126/science.abb2473}. Likewise, the frequency of the driving laser is orders of magnitude larger than the oscillation frequency of the time-crystalline phase in atomic gases \cite{wadenpfuhl_emergence_2023,wu2024dissipative}. Time crystals thus not only provide a stabilization mechanism; they also down-convert their input frequency. This motivates searches for optimal physical platforms that provide signals at different technologically relevant timescales.

The stabilization mechanism we propose relies on the attractiveness of limit cycles, which cannot arise in an isolated, conservative physical system.
While dissipation has been closely linked to clock precision via thermodynamic uncertainty relations~\cite{Horowitz2020} and the second law of thermodynamics~\cite{Meier2025a,Milburn2020}, we show that it plays a second, distinct role in timekeeping: it gives rise to the attractive trajectory in phase space that enables a stable clock.
Contrary to the prevailing view, it is therefore not only precision that carries an unavoidable thermodynamic cost.
It is \textit{stability} itself that comes at the price of dissipation, opening a new frontier for thermodynamic uncertainty relations far beyond timekeeping.

\section*{Acknowledgments}
The authors thank Yuri Minoguchi, Jan Kumlin, and Parvinder Solanki for discussions.
This work was supported by funding from the Austrian Science Fund (FWF) (Grant-DOI 10.55776/F101200 and Grant DOI~10.55776/COE1), the European Union (NextGenerationEU), the SNSF through the Swiss Quantum Initiative, and the European Research Council through the ERC Synergy Grant SuperWave (Grant No.~101071882) and the ERC Consolidator Grant Cocoquest (Grant Agreement No.~101043705).
Views and opinions expressed are however those of the authors only and do not necessarily reflect those of the European Union, and the European Union can not be held responsible for them.

The authors declare that they are filing a patent related to this work.

FR developed the theoretical and numerical methods for modeling time crystals.
FM developed the clock theory and data analysis.
MH and TP supervised the project.
FR wrote the initial manuscript draft with inputs from FM.
All authors contributed to discussions and the final manuscript.
\section*{Data Availability}
The simulation code and data are available from the authors upon reasonable request.
\section*{Appendices}
\appendix
\section{Time Crystal Models}
\label{app:tc-models}
Before we introduce the models, we fix the notational convention. In the following, we consider an ensemble of two-level (spin-1/2) or three-level (spin-1) particles. The particle index is labeled using a Latin letter, e.g., $k$, and the energy levels are indicated by Greek letters, e.g., $\alpha$. We denote the operators acting on the $k$th particle
\begin{align}
\begin{split}
    \transitor{k}{\alpha \beta} &= \ket{\alpha}_k\bra{\beta} \\ 
    \pop{k}{\alpha} &= \ket{\alpha}_k\bra{\alpha}
\end{split}
\end{align}
and write global operators using capital letters
\begin{align}
\begin{split}
    \Transitor{\alpha \beta} &= \sum_i \transitor{k}{\alpha \beta} \\ 
    \Pop{\alpha} &= \sum_i \pop{k}{\alpha}. 
\end{split}
\end{align}
The spin components for the spin-1/2 case with two energy levels $\{\ket{\gr}, \ket{\ex}\}$ read
\begin{align}
\label{eq:spin-1/2}
\begin{split}
    \spin_x &= \frac{1}{2} (\Sigmadz + \Sigmazd) \\
    \spin_y &= \frac{1}{2 \imagUnit} (\Sigmadz - \Sigmazd) \\
    \spin_z &= \frac{1}{2} (\Pop{\gr} - \Pop{\ex}).
\end{split}
\end{align}
In the spin-1 case with three energy levels $\{\ket{\gr}, \ket{\ex}, \ket{\ryd}\}$, we define
\begin{align}
\begin{split}
    \spin_x &= \frac{1}{\sqrt{2}} (\Sigmadz + \Sigmazd + \Sigmazu + \Sigmauz) \\
    \spin_y &= \frac{1}{\sqrt{2} \imagUnit} (\Sigmadz - \Sigmazd + \Sigmazu - \Sigmauz)  \\
    \spin_z &= \Pop{\gr} - \Pop{\ryd}.
\end{split}
\end{align}
Dissipation arises due to jump channels with corresponding lowering operators $\jumpOp$. On the ensemble level, it can be modeled using superoperators $\diss$ that act on the density matrix $\densMat$
\begin{align}
\label{eq:diss}
\begin{split}
    \diss_{\opL}[\densMat] = \opL \densMat\opL^\dagger - \frac{1}{2} \acom{\opL^\dagger \opL}{\densMat}.
\end{split}
\end{align}
\subsection{PO-Based Time Crystal}
\label{app:po_based_time_crystal}
We study an ensemble of $N$ spin-1/2 particles with a ground state $\ket{\gr}$ and an excited state $\ket{\ex}$. The Hamiltonian in the laboratory frame is determined by the atomic energy of the excited state $\omega_{\ex}$ and a driving term
\begin{align}
\begin{split}
    \ham 
    &= \omega_\ex \Pop{\ex} + \left(\Sigmadz + \Sigmazd \right) \Dipole \cdot \Efield,
\end{split}
\end{align}
where $\Dipole$ is the atomic dipole moment, which we assume to be real, and $\Efield$ is the electric field. Neglecting the stochastic phase $\phi(t)$ (cf. Eq.~\eqref{eq:Efield}), fixing the laser on the atomic resonance $\laserFreq = \omega_\ex$, and introducing the Rabi frequency $\Omega = \Dipole \cdot \Efield_0$, we obtain the Hamiltonian in the rotating frame from Ref.~\cite{iemini2018boundary}
\begin{align}
\begin{split}
    \ham 
    &= \frac{\Omega}{2} \left(\Sigmadz + \Sigmazd \right).
\end{split}
\end{align}
In addition to the coherent time evolution, the model is subject to a single global dissipation channel with jump operator $\jumpOp = \Sigmadz$ and rate $\kappa$. Therefore, the master equation in the noiseless case reads
\begin{align}
\label{eq:noiseless-master-eq-btc}
\begin{split}
    \dt \densMat 
    &= \imagUnit \frac{\Omega}{2} \com{\rho}{\Sigmadz + \Sigmazd} \\
    &\equalPhantom+ \frac{2 \kappa}{N} \left( \Sigmadz \densMat \Sigmazd - \frac{1}{2} \acom{\Sigmazd \Sigmadz}{\densMat} \right)
\end{split}
\end{align}
Here, the dissipative term is divided by $N$ to prevent superextensivity, cf. the Kac factor~\cite{kac1963van}. Due to the all-to-all type of its (dissipative) interaction, this model can be described by a set of mean-field equations in the thermodynamic limit~\cite{mattes2025long}. At $\Omega = \kappa$, a bifurcation leads to the annihilation of the only stable fixed points and two center points emerge. At $\Omega > \kappa$, the time independence of Eq.~\eqref{eq:noiseless-master-eq-btc} is broken and the dynamics moves on non-isolated periodic orbits (POs) around the centers. In the main text, we fix $\Omega = 5 \kappa$ to move deep into the time-crystalline regime.
\subsection{LC-Based Time Crystal}
We consider an ensemble of $N$ three-level particles with ladder-type energy structure $\ket{\down} \leftrightarrow \ket{\zero} \leftrightarrow \ket{\up}$. Here, $\ket{\gr}$ is the atomic ground state, $\ket{\zero}$ corresponds to an intermediate state with finite lifetime, and $\ket{\up}$ is a Rydberg state with negligible decay. The Hamiltonian in the lab frame reads
\begin{align}
\label{eq:noisy-ham-lab-frame-three-lvl}
\begin{split}
    \ham
    &= \omega_\ex \Pop{\ex} + \omega_\ryd \Pop{\ryd} \\
    &\equalPhantom+ \left( \Dipole \left(\Transitor{\gr \ex} + \Transitor{\ex \gr} \right) + \dipole \left(\Transitor{\ex \ryd} + \Transitor{\ryd \ex} \right)\right) \Efield \\
    &\equalPhantom+ \frac{\chi}{N} \sum_{i < j} \nup{i} \nup{j},
\end{split}
\end{align}
where $\omega_\ex$ ($\omega_\ryd$) is the energy of the intermediate (Rydberg) state, $\Dipole$ is the dipole of the lower transition, $\dipole$ is the dipole of the upper transition, and $\chi$ is the interaction strength. The term in the last equation describes the Rydberg density-density interaction, which we assume to have infinite range for simplicity. Note that, as for the PO time crystal, the all-to-all character of the interaction necessitates a Kac factor to allow for a well-defined thermodynamic limit. Also, as for the PO model, we note that a mean-field treatment is valid for $N \rightarrow \infty$ in the noiseless case. 

For the spin-1 model, the electric field consists of two components
\begin{align}
\begin{split}
    \Efield(t) 
    &= \Efield_0 \cos \left(\laserFreq t + \phi(t) \right) + \Efield_0' \cos \left(\laserFreq' t + \phi'(t) \right),
\end{split}    
\end{align}
where the primed quantities are associated with the upper transition.
In the noiseless case $\phi(t) = \phi'(t) = 0$, we can again move to the rotating picture using the standard procedure. Introducing the Rabi frequencies for the lower $\Omega = \Dipole \cdot \Efield_0$ and upper transition $\omega = \dipole \cdot \Efield_0'$ as well as the lower $\Delta = \laserFreq - \omega_\ex$ and upper detuning $\delta = \laserFreq' - \omega_\ryd + \omega_\ex$, we obtain the noiseless Hamiltonian
\begin{align}
\label{eq:Hamiltonian}
\begin{split}
    \ham
        &= -\Delta (\Nzero + \Nup) - \delta \Nup \\
        &\equalPhantom + \frac{1}{2} \left(\Omega \Sigmadz + \omega \Sigmazu + {\rm H.c.}\right) \\
        &\equalPhantom+ \frac{\chi}{N} \sum_{i < j} \nup{i} \nup{j}.
\end{split}
\end{align}
The model is subject to $N$ local dissipation channels on the intermediate state with jump operators $\jumpOp_k = \transitor{k}{\gr \ex}$ and uniform rates $\gamma_k = \gamma$, where $k = 1, 2, \hdots, N$. The noiseless master equation reads
\begin{align}
    \dt \densMat = \imagUnit \com{\densMat}{\ham} + \gamma \sum_k \diss_{\transitor{k}{\gr \ex}}[\densMat].
\end{align}
In the main text, we fix $\Omega = 5 \gamma$, $\omega = 12 \gamma$, $\Delta = -2.5 \gamma$, $\delta = 0$, and $\chi = -18 \gamma$. A mean-field phase diagram in the $\Omega - \Delta$ plane for the noiseless case is shown in Fig.~2 of Ref.~\cite{russo2025quantum} (note that the convention for the Rabi frequencies there differs for a factor of 2). Unlike the PO time crystal, this model features a Hopf bifurcation, giving rise to a limit cycle (LC).
\section{Rotating Picture for Finite Noise}
\label{app:rotating-picture}
Here, we calculate the Hamiltonian in the rotating picture for white frequency noise, or, equivalently, random-walk phase noise 
\begin{align}
\begin{split}
    \dd \phi(t) &= \sqrt{2D} \dd W \\
    \dd \phi'(t) &= \sqrt{2D'} \dd W'.
\end{split}
\end{align}
We work in the spin-1 case; we will note during the calculation at which step the spin-1/2 case can be deduced. To move to the rotating picture, we employ the unitary
\begin{align}
\label{eq:unitary}
    \opU = \e{\imagUnit \left((\laserFreq t + \phi(t)) \Nzero + ((\laserFreq + \laserFreq') t + \phi(t) + \phi'(t)) \Nup \right)}.
\end{align}
For the derivation of the differential we use Itô calculus~\cite{cohen2015stochastic}. We first investigate a function $f(t, x, y)$, where $dx = \mu_x \dd t + \sigma_x \dd W_x$ and $dy = \mu_y \dd t + \sigma_y \dd W_y$. In addition to the usual Itô rules, we assume correlated Brownian motions $\dd W_x \dd W_y = C\dd t$. Then, dropping all terms that are $\order{\dd t^{\frac{3}{2}}}$, we obtain
\begin{align}
\label{eq:Ito-differential}
\begin{split}
    df 
    &= f_t \dd t + f_x dx + f_y dy \\
    &\equalPhantom+ \frac{1}{2} f_{xx} dx^2 + \frac{1}{2} f_{yy} dy^2 + f_{xy} dx dy \\ 
    &= \left(f_t + f_x \mu_x + f_y \mu_y  \right) \dd t \\
    &\equalPhantom + \left( \frac{1}{2} f_{xx} \sigma_x^2 + \frac{1}{2} f_{yy} \sigma_y^2 + f_{xy} \sigma_x \sigma_y C \right) \dd t \\
    &\equalPhantom+ f_x \sigma_x \dd W_x + f_y \sigma_y \dd W_y \\ 
\end{split}
\end{align}
Applying this formula to the unitary from Eq.~\eqref{eq:unitary}, we obtain its differential
\begin{align*}
    d\opU 
    &= \left( \parDer{\opU}{t} + D \doubleParDer{\opU}{\phi} + D' \doubleParDer{\opU}{\phi'} + 2 C \sqrt{D D'} \parDer{}{\phi} \parDer{}{\phi'} \opU \right) \dd t \\
    &\equalPhantom+ \sqrt{2D} \parDer{\opU}{\phi} \dd W + \sqrt{2D'} \parDer{\opU}{\phi'} \dd W' \\
    &= \imagUnit (\laserFreq \Nzero + (\laserFreq + \laserFreq') \Nup) \opU \dd t \\
    &\equalPhantom- D (\Nzero + \Nup)^2 \opU \dd t - D' (\Nup)^2 \opU \dd t \\
    &\equalPhantom- 2 C\sqrt{D D'} (\Nzero + \Nup) \Nup \opU \dd t 
    \\ &\equalPhantom + \imagUnit \sqrt{2D} (\Nzero + \Nup) \opU \dd W + \imagUnit \sqrt{2D'} \Nup \opU.
\end{align*}
Since the Hamiltonian transforms as usual in Itô calculus $\ham \rightarrow \opU \ham \opU^\dagger + \imagUnit \frac{\dd\opU}{\dd t} \opU^\dagger$, we obtain
\begin{align*}
    \effHam 
    &= -(\Delta + \dot{\phi}) \Nzero - (\Delta + \delta + \dot{\phi} + \dot{\phi'}) \Nup \\
    &\equalPhantom+  \Omega \left(\Transitor{\gr \ex} + \Transitor{\ex \gr} \right) + \omega \left(\Transitor{\ex \ryd} + \Transitor{\ryd \ex} \right) \\
    &\equalPhantom - \imagUnit D (\Nzero + \Nup)^2 \dd t - \imagUnit D' (\Nup)^2 \dd t \\
    &\equalPhantom- 2 \imagUnit C\sqrt{D D'} (\Nzero + \Nup) \Nup,
\end{align*}
where $\dd W \dd W' = C\dd t$ for correlated noise processes. Here, we omitted the interaction terms and the non-Hermitian terms from quantum jumps for brevity. The spin-1/2 case is obtained by setting $\omega$, $\delta$, all operators invloving $\ket{\up}$, and all primed quantities to 0, see Eq.~\eqref{eq:effH}. In the spin-1 case, we consider anticorrelated noise between the two lasers $\dd W = -\dd W'$, $D = D'$, which entails $C = -1$. Then, the Hamiltonian simplifies to 
\begin{align}
\begin{split}
    \effHam 
    &= -(\Delta + \dot{\phi}) \Nzero - (\Delta + \delta) \Nup \\
    &\equalPhantom+  \Omega \left(\Transitor{\gr \ex} + \Transitor{\ex \gr} \right) + \omega \left(\Transitor{\ex \ryd} + \Transitor{\ryd \ex} \right) \\
    &\equalPhantom - \imagUnit D \Nzero^2 \dd t.
\end{split}
\end{align}
We deduce that, in the anticorrelated case, the noise acts on the intermediate-state detuning. The wavefunction follows a stochastic Schrödinger equation
\begin{align}
\label{eq:traj-phase-noise}
\begin{split}
    d\ket{\psi} 
    &= -\imagUnit \ham \ket{\psi} \dd t \\
    &\equalPhantom- D \left(\Nzero \right)^2 \ket{\psi} \dd t + \imagUnit \sqrt{2D} \Nzero \ket{\psi} \dd W.
\end{split}
\end{align}
where $\ham$ is the noiseless Hamiltonian from Eq.~\eqref{eq:Hamiltonian}.
\section{Description on the Ensemble Level}
\label{app:master-eq}
From Eq.~\eqref{eq:traj-phase-noise}, we obtain for the conditional density matrix (again not writing quantum jumps for brevity)
\begin{align}
\label{eq:densmat-w-noise}
\begin{split}
    d \densMat_\text{c} 
    &= d \ket{\psi} \bra{\psi} + \ket{\psi} d \bra{\psi} + d \ket{\psi} d \bra{\psi} \\ 
    &= -\imagUnit \com{\ham - \dot \phi \Nzero}{\densMat_\text{c}} \dd t + 2D \diss_{\Nzero}[\densMat_\text{c}] \dd t,
\end{split}
\end{align}
Because in the Itô picture $\classExpVal{\dd W \densMat_\text{c}} = \classExpVal{\dd W} \classExpVal{\densMat_\text{c}} = 0$, averaging over noise realization gives, 
\begin{align}
\label{eq:densmat-w-noise-avg}
\begin{split}
    \dt \densMat
    &= -\imagUnit \com{\ham}{\densMat} + 2D \diss_{\Nzero}[\densMat].
\end{split}
\end{align}
We note that, despite the global character of the dephasing term, no Kac factor is needed. As a consequence, a mean-field approximation is not valid in the thermodynamic limit, and we need to employ a second-order cumulant expansion for simulations on the ensemble level.
\section{Estimating Frequency Stability}
\label{SM:tick_identification}
This appendix details how frequency stability is conventionally quantified (Appendix~\ref{SM:subsec_freq_stab}), and how we numerically determine frequency stability in our model (Appendix~\ref{SM:subsec_tick_identification}).

\subsection{Allan Deviation}
\label{SM:subsec_freq_stab}

The Allan deviation is a measure that captures the stability of an oscillator's frequency using its timing error $x(t)$.
The latter, in turn, quantifies how far off the oscillator clock is at time $t$ compared to an ideal clock.
For a noisy oscillator with frequency $f_L$ and phase error $\delta \varphi(t)$, the timing error is obtained as $x(t)=\delta\varphi(t)/(2\pi f_L)$.
Here, we estimate the timing error from the positions of successive peaks in the time-crystal output.
To this purpose, we numerically determine the time $t_n^*$ at which the $n$th peak occurs (see the next Appendix~\ref{SM:subsec_tick_identification}) and compare it to the ideal peak time $t_n=n/f_0$, where $f_0$ is the (dominant) frequency of the time crystal.
The timing error after the $n$th cycle is then given by $x(t_n)=t_n^*-t_n$.

To obtain the Allan deviation, one defines the fractional frequency error over the time interval $[t,t+\tau]$ as $\overline y_t(\tau) = \left(x(t+\tau)-x(t)\right)/\tau$.
Allan deviation measures the oscillator's frequency stability over a time interval of width $\tau$ and can be calculated via~\cite{Allan1966,Riley2008}
\begin{align}
    \sigma_y^2(\tau) &= \frac{1}{2}{\rm E}[(\overline y_\tau(\tau)-y_0(\tau))^2].
\end{align}
For random walk timing errors the Allan deviation decays as $\sigma_y(\tau)\sim \tau^{-1/2}$, whereas for white noise, $\sigma_y(\tau)\sim \tau^{-1}$, for long integration times $\tau$.
Here, we estimate the Allan deviation using the errors $x(t_n)$ obtained at the times $t_n$ using the overlapping Allan deviation estimator~\cite{Riley2008}.

\subsection{Tick Identification}
\label{SM:subsec_tick_identification}
\begin{figure}[t]
    \centering
    \includegraphics[width=\linewidth]{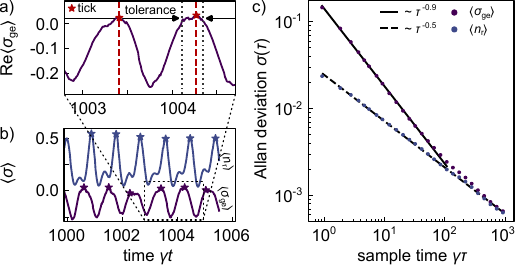}
    \caption{Comparison of the Allan deviation for the LC-based time crystal when using coherences or populations as the clock signal. See Appendix~\ref{app:tc-models} for parameters.
    a)~Numerical identification of the ticks using the peaks in the time-crystal output.
    b)~Comparison of coherence (lower) and Rydberg population (upper) as the output signal.
    c)~The population signal is not affected by the residual white phase noise and thereby achieves an improved Allan deviation at low integration times compared to the coherence.}
    \label{fig:Adev_Coh_vs_Pop}
\end{figure}

This section details the tick and error identification method used to analyze the time-crystal signal.
Here, the latter is denoted as $I(t)$ and corresponds to either ${\rm Im}\expVal{\Transitor{\gr \ex}}$ for the PO-based time crystal, or ${\rm Re}\expVal{\Transitor{\gr \ex}}$ and $\expVal{\Nup}$ for the LC-based model.

First, we compute the Fourier transform of the noisy output and choose the dominant frequency component of the time crystal as the frequency $f_0$ of the ideal reference oscillator.

Second, we identify the ticks by locating the peaks of the output signal $I(t)$, requiring a minimum peak separation of around $0.7 / f_0$ (Fig.~\ref{fig:Adev_Coh_vs_Pop}a).
The tolerance of $\sim 70\%$ of the average period is chosen heuristically by minimizing the Allan deviation at $\gamma\tau = 10^2$, ensuring that the number of overcounted and missed ticks is minimal.

Both the calibration of $f_0$ and the tick identification tolerance use the entire time trace in this work to ensure robust statistics.
This does not impose any restrictions: in practice, the calibration would only need to be done once for the initial run of the experiment and could then be reused arbitrarily often.

Third, the timing error $x(t_n)$ is calculated as the difference between numerically identified tick times and $t_n = n/f_0$.
Constant drifts in $x(t_n)$ are subtracted to account for a potential miscalibration of $f_0$.
This, however, does not affect the Allan deviation.

Finally, we use the overlapping Allan deviation formula from Ref.~\cite{Riley2008} to estimate the fractional frequency stability from the set of timing errors $x(t_n)$.

In the main text, the total coherence $\expVal{\Transitor{\gr \ex}}$ is considered as the clock signal, which can be obtained from a phase-sensitive transmission measurement.
An alternative is to use the Rydberg population $\expVal{\Nup}$, which is connected experimentally to the intensity of the transmitted light on the upper transition (Fig.~\ref{fig:Adev_Coh_vs_Pop}b).
Notably, in contrast to the coherence, the population is not impacted by the noisy drive.
As a result, white phase noise is filtered from the population signal, and the Allan deviation can be further improved at short times (Fig.~\ref{fig:Adev_Coh_vs_Pop}c).
\section{Cumulant Expansion}
\label{app:ce}
We perform the time evolution of expectation values consisting of combinations of $\sigma^{(k)}_{\alpha \beta}$ and $\hat{n}^{(k)}_{\alpha}$. The equation of motion reads
\begin{eqnarray}
\label{eq:general_eom}
    \partial_{t}  \langle \hat{A} \rangle = \imagUnit \langle [\hat{H}, \hat{A}] \rangle + \sum_k \langle \mathcal{D}_{\jumpOp_k}^*[\hat{A}] \rangle,
\end{eqnarray}
for an arbitrary operator $\hat{A}$, where 
\begin{align}
\label{eq:dual-diss}
\begin{split}
    \diss_{\opL}^*[\opA] = \opL^\dagger \opA \opL - \frac{1}{2} \acom{\opL^\dagger \opL}{\densMat}
\end{split}
\end{align}
is the dual of the dissipator from Eq.~\eqref{eq:diss}. Due to the many-body interactions, single-site observables couple to two site quantities, e.g., for the LC-based time crystal
\begin{align*}
     \dt \expVal{\transitor{k}{\gr \ryd}}
        &= \imagUnit (\Delta + \delta) \expVal{\transitor{k}{\gr \ryd}} 
        + \imagUnit \frac{\Omega}{2} \expVal{\transitor{k}{\ex \ryd}} - \imagUnit \frac{\omega}{2} \expVal{\transitor{k}{\gr \ex}} \\
        &\equalPhantom - \imagUnit \frac{\chi}{N} \sum_{l \neq k} \expVal{\transitor{k}{\gr \ryd} \nup{l}}.
\end{align*}
The two-site operators, in turn, couple to third-order terms and so forth until the $N$th order, leading to a number of equations that is exponential in $N$. Here, we close the equation hierarchy at the second order by approximating three-body expectation values~\cite{kubo_generalized_1962}:
\begin{align}
\begin{split}
    &\langle\hat{\sigma}^{(k)}{} \hat{\sigma}^{(l)}{} \hat{\sigma}^{(m)}{}\rangle
    \\ &
    \approx  
    \langle\hat{\sigma}^{(k)}{} \hat{\sigma}^{(l)}{}\rangle \langle\hat{\sigma}^{(m)}{}\rangle  
    + \langle\hat{\sigma}^{(k)}{} \hat{\sigma}^{(m)}{}\rangle  \langle\hat{\sigma}^{(l)}{}\rangle  
    \\ &\hphantom{=}
    + \langle\hat{\sigma}^{(k)}{}\rangle  \langle\hat{\sigma}^{(l)}{} \hat{\sigma}^{(m)}{}\rangle  
    -2 \langle\hat{\sigma}^{(k)}{}\rangle  \langle\hat{\sigma}^{(l)}{}\rangle  \langle\hat{\sigma}^{(m)}{}\rangle ,
\end{split}
\end{align}
where we omitted the spin indices.

Simulations in the thermodynamic limit are performed by exploiting homogeneity $\expVal{\transitor{k}{\alpha \beta}} = \expVal{\transitor{l}{\alpha \beta}}$ for all $k, l = 1, 2, \hdots, N$.
Thanks to the all-to-all character of interaction, two-body expectation values are independent of the distance between distinct particles $i$ and $j$, and we only need to consider a single geometry-agnostic set of them.
For the spin-1 model, the cumulant expansion can be found in the supplemental material of Ref.~\cite{russo2025quantum}.

Here, the second order cumulant expansion for the PO-based time crystal is shown in full detail. 
To incorporate the effect of the noisy drive, we include the term from Eq.~\eqref{eq:densmat-w-noise-avg} into the master equation~\eqref{eq:noiseless-master-eq-btc}:
\begin{align}
\label{eq:noisy_me_btc}
\begin{split}
    \dt \densMat 
    &= \imagUnit \frac{\Omega}{2} \com{\rho}{\Sigmadz + \Sigmazd}  \\
    &\equalPhantom+ \frac{2 \kappa}{N} \left( \Sigmadz \densMat \Sigmazd - \frac{1}{2} \acom{\Sigmazd \Sigmadz}{\densMat} \right) \\
    &\equalPhantom+ 2D \left(\Nzero \densMat \Nzero - \frac{1}{2}\left\{\Nzero^2,\densMat\right\}\right).
\end{split}
\end{align}
In the following, we rewrite Eq.~\eqref{eq:noisy_me_btc} using conventional spin algebra notation with the spin-$N/2$ operators $\hat S_\alpha$, $\alpha \in \{ x, y, z\}$, see Eq.~\eqref{eq:spin-1/2}.
Given $N$ particles, the total spin is $S=N/2$.
Moreover, we introduce the raising/lowering operators $\hat S_\pm = \hat S_x \pm i \hat S_y$.
The evolution equation for an arbitrary expectation value $\expVal{\hat A}$ reads (cf. Eqs.~\eqref{eq:general_eom} and~\eqref{eq:dual-diss}):
\begin{align}
    \partial_t \expVal{\hat A} &= \imagUnit \Omega \expVal{[\hat S_x,\hat A]}  + \frac{\kappa}{S} \expVal{\hat{\mathcal D}_{\hat S_+}^*[ \hat A]} + 2D \expVal{\hat{\mathcal D}_{\hat S_z}^*[ \hat A]}.
\end{align}

To write down the cumulant expansion to second order the following algebraic identities will be of use:
\begin{align}
\begin{split}
    \hat{\mathcal D}_{\hat S_z}^*[ \hat S_\alpha]  &= -\frac{1}{2}\left[\hat S_z,\left[ \hat S_z, \hat S_\alpha \right]  \right] \\
    \hat{\mathcal D}_{\hat S_+}^*[ \hat S_\alpha]
    &= \frac{1}{2}\left( \left[\hat S_+, \hat S_\alpha\right]\hat S_- - \hat S_+ \left[\hat S_-, \hat S_\alpha\right] \right).
\end{split}
\end{align}
We obtain for the evolution equations (dropping the expectation values for brevity)
\begin{align}
\begin{split}
    \partial_t \hat S_x &= \frac{\kappa}{2S}\{\hat S_x, \hat S_z\} - D\hat S_x \\
    \partial_t \hat S_y &= -\Omega\hat S_z + \frac{\kappa}{2S}\{\hat S_y, \hat S_z\} - D\hat S_y \\
    \partial_t \hat S_z &= +\Omega\hat S_y - \frac{\kappa}{S}\left((\hat S_x)^2 + (\hat S_y)^2\right).
\end{split}
\end{align}
Next, we define the normalized moments $m_\alpha = \langle S_\alpha\rangle /S$, and the second-order cumulants $\eta_{\alpha \beta} = \langle S_\alpha S_\beta \rangle /S^2 - m_\alpha m_\beta$.
In the thermodynamic limit $N\to\infty$, the spins commute, giving $\eta_{\alpha \beta}=\eta_{\beta \alpha}$ to leading order in $N$.
The first-order moments are governed by
\begin{align}
\begin{split}
    \partial_t m_x &= \kappa (\eta_{xz} + m_xm_z) - D m_x \\
    \partial_t m_y &= - \Omega m_z + \kappa (\eta_{yz}+m_ym_z)  - D m_y \\
    \partial_t m_z &= + \Omega m_y - \kappa \left( \eta_{xx} +m_x^2  +  \eta_{yy} +m_y^2\right).
\end{split}
\end{align}
Setting $\eta_{\alpha \beta} = 0$ and $D=0$, we recover the mean-field equations from Ref.~\cite{iemini2018boundary}.
Setting $\eta_{\alpha \beta}=0$ to truncate the cumulant expansion at first order, we find that $m^2 := m_x^2 + m_y^2 + m_z^2$ is not conserved.
Instead, $\partial_t m^2 = -2D(m_x^2 + m_y^2)\leq 0$, showing that to lowest order mean field, no PO-based time crystal exists in the presence of non-zero noise $D>0$.

The second order expansion is obtained by setting all third and higher order cumulants to zero.
It reads
\begin{align}
\begin{split}
    \partial_t \eta_{xx} &= 2\kappa\left(m_x \eta_{xz} + m_z \eta_{xx}\right)  \\
    &\equalPhantom - 2D \eta_{xx} + 2D (\eta_{yy} + m_{y}^2) \\
    \partial_t \eta_{yy} &= -2\Omega \eta_{yz} + 2\kappa\left(m_y \eta_{yz} + m_z \eta_{yy}\right) \\
    &\equalPhantom - 2D \eta_{yy} + 2D (\eta_{xx} + m_x^2) \\
    \partial_t \eta_{zz} &= 2\Omega \eta_{yz} - 2\kappa\big(2 m_{x}\eta_{xz} + 2 m_y \eta_{yz}\big)
\end{split}
\end{align}
as well as
\begin{align}
\begin{split}
    \partial_t \eta_{xy} &= -\Omega\eta_{xz} + \kappa\left(m_x \eta_{yz} + m_y \eta_{xz} + 2m_z \eta_{xy}\right) \\
    &\equalPhantom - 2D \eta_{xy} -2D (\eta_{xy}+m_xm_y) \\
    \partial_t \eta_{yz} &= -\Omega (\eta_{zz} - \eta_{yy}) - \kappa\big(2m_x \eta_{xy}+ 2m_y \eta_{yy} \\
    &\equalPhantom -(m_z \eta_{yz} + m_y \eta_{zz})\big) - D\eta_{xz} \\
    \partial_t \eta_{xz} &= \Omega \eta_{xy} - \kappa\big(2m_x \eta_{xx} + 2m_y \eta_{xy}  \\
    &\qquad  - (m_z \eta_{xz} + m_x \eta_{zz}) \big) -D\eta_{yz}.
\end{split}
\end{align}
\section{Fragility of the PO-based time crystal}
\label{SM:amplitude_damping_Dicke_TC}
\begin{figure}[t]
    \centering
    \includegraphics[width=\linewidth]{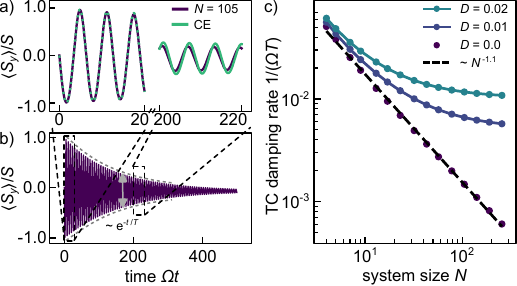}
    \caption{Damping in the PO-based time crystal, with $\Omega=1$ and $\kappa=0.2$.
    a)~Comparison between the dynamics obtained from a cumulant expansion (CE) and from an exact simulation for $N=105$ particles.
    b)~The damping is quantified via an exponential envelope fit.
    c)~Without external noise, the damping decreases linearly in system size.
    In the presence of non-zero laser noise, however, the damping rate remains finite despite the growing system size, confirming the absence of a PO-based time crystal for imperfect drives.}
    \label{fig:LO_CE_vs_N}
\end{figure}

This section provides additional detail concerning the damping of the time-crystal oscillations when the PO-based model is subjected to an imperfect drive.
In the main text it was shown that damping is observed in the thermodynamic limit for a noisy laser using a second-order cumulant expansion (Fig.~\ref{fig:dynamics-2ce}). Here, we provide evidence that higher order cumulants are indeed negligible even for large particle numbers.
To this purpose, we compare the second-order cumulant method to an exact numerical simulation of the Lindblad master equation for $N=105$ particles and find agreement both at short and long times~(Fig.~\ref{fig:LO_CE_vs_N}a).

Moreover, we confirm the damping directly using the exact numerics. Crucially, here, finite-size damping must be distinguished from damping due to the noisy drive.
The damping is quantified by extracting a characteristic damping time scale $T$ from an exponential envelope fit to the time-crystal oscillations (Fig.~\ref{fig:LO_CE_vs_N}b).
For a fixed noise $D$ in the drive, the damping rate $1/T$ is then determined for system sizes ranging between $N=4$ and $N=256$ (Fig.~\ref{fig:LO_CE_vs_N}c).

The analysis shows that $T \sim N^{1.1}$ for $D=0$, i.e., the damping time rate vanishes linearly when increasing the system size and we recover the time-crystalline phase as $N\to\infty$.
For $D>0$, however, the damping rate approaches a finite constant value as $N$ is increased, confirming that noise leads to the damping of the PO-based time crystal.

\section{Matrix Product State Simulations}
\label{app:mps}
For the non-Hermitian time evolution between quantum jumps, matrix product state (MPS) simulations of finite Rydberg ensembles were performed using the $\opW^{II}$ method introduced in Ref.~\cite{zaletel_time-evolving_2015}. In particular, we use Eqs.~(77)-(79) from Ref.~\cite{paeckel_time-evolution_2019} with the number of interaction terms crossing each bond $N_j = 1$ for all-to-all interactions. We identify
\begin{align}
\begin{split}
    \opA &= \unityOp \\
    \opB &= \hat{n}_\ryd \\
    \opC &= \frac{\chi}{N} \hat{n}_\ryd \\
    \opD &= \ham_\text{loc},
\end{split}
\end{align}
where $\ham_\text{loc}$ is the non-interacting part of the effective Hamiltonian (including the noisy detuning). 

To model the noise, we use a Ornstein-Uhlenbeck process with finite correlation time of $1/\invTimeScaleOU$. Here, the two-time correlation of the frequency is 
\begin{align}
\label{eq:two-time-corr-OU}
\begin{split}
    \classExpVal{\delta \omega (t) \delta \omega (t')} &= \frac{C}{2 \invTimeScaleOU} \e{-\invTimeScaleOU|t-t'|}. 
\end{split}
\end{align}
In this case, the phase follows a Fokker-Planck equation~\cite{avan1977two}
\begin{align}
    \ddot \phi + \invTimeScaleOU \dot \phi = F(t)
\end{align}
where $\classExpVal{F(t) F(t')} = C \delta(t-t')$ and we can perform the update step for the time derivative of the phase
\begin{align}
\label{eq:update-ou}
    \dot{\phi}_{n+1} = \dot{\phi}_n \e{- \invTimeScaleOU \Delta t} + \sqrt{D \invTimeScaleOU (1 - \e{-2 \invTimeScaleOU \Delta t})} \xi_n,
\end{align}
where $\xi_n \sim \mathcal{N}(0,1)$ is an iid. Gaussian with zero mean and unit variance. In the limit of $C, \invTimeScaleOU \rightarrow \infty$, when keeping $\frac{C}{\invTimeScaleOU^2}$ constant, this noise process is effectively white and we can identify $2D = \frac{C}{\invTimeScaleOU^2}$. Numerically, this is ensured when choosing
\begin{align}
\label{eq:numerical-white-noise-ou}
    \Delta t^{-1} \gtrsim \invTimeScaleOU \gg \max(\omega_\text{sys}),
\end{align}
where $\Delta t$ is the time step and $\max(\omega_\text{sys})$ is the maximum physical energy scale of the system.  The right inequality thus ensures that the noise correlations die off much faster than any system time scale, ensuring that the noise process is effectively white. On the other hand, the left inequality ensures that the noise does not become uncorrelated within a single time step and we can use the update from Eq.~\eqref{eq:update-ou}. 

\begin{figure}[h]
    \centering
    \includegraphics[]{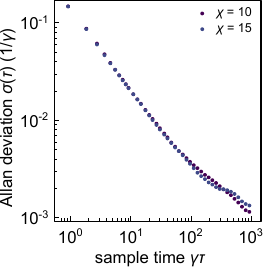}
    \caption{Allan deviation comparison for different bond dimensions, and $N=40$. Deviations at large sample times are due to limited statistics.}
    \label{fig:bond_comparison}
\end{figure}

For our simulations in the main text, we choose a bond dimension of $\chimax = 10$, $\Delta t = 10^{-3} \gamma$, $\invTimeScaleOU = 1000 \gamma^{-1}$, $D = 0.01 \gamma$, and propagate until $\gamma t = 10^4$. Comparison of the Allan deviation for different bond dimensions is shown in Fig.~\ref{fig:bond_comparison}.

\bibliography{bibliography}

\end{document}